# Scattering in Accelerated Space-Time-Modulation Systems

**Klaas De Kinder, Amir Bahrami, Cédric D’Exelle and Christophe Caloz**

*Department of Electrical Engineering, KU Leuven, Leuven, 3000, Belgium*

## Current status

Space-time-modulation (STM) systems are electromagnetic structures in which the constitutive parameters are deliberately engineered to vary in both space and time [1]. By exploiting the coupled spatial and temporal degrees of freedom, these systems enable unprecedented control over electromagnetic waves, extending the possibilities offered by purely spatial structuring or temporal modulation alone. In the simplest and most studied configurations to date, the modulation travels at a constant velocity. Accelerated space-time modulation generalizes these configurations by making the entire modulation trajectory, rather than merely its velocity, a design degree of freedom. This extension is physically significant: for a uniformly moving modulation, the Doppler frequency transformation is set by its velocity [2], whereas an accelerating modulation produces a time-dependent Doppler frequency shift (chirping). This transition from velocity engineering to trajectory engineering enables dynamic control of the spectral and temporal profiles of interacting waves.

Two main classes of accelerated systems can be distinguished: interfaces and media. Accelerated *interfaces* consist of moving boundaries whose velocities change with time. Their nonuniform motion gives rise to generalized frequency chirping. Beyond this continuous frequency transformation, variations in interface velocity can trigger successive scattering events, enabling more intricate control over the spectral content and temporal evolution of electromagnetic pulses [3]. Accelerated *media*, in contrast, involve space-time variations distributed throughout a spatial region rather than localized at a single moving boundary. By engineering the space-time evolution of the electromagnetic parameters, these systems can reproduce aspects of electromagnetic propagation in non-inertial or curved spacetime. In particular, suitably engineered modulations produce curved ray trajectories and light bending, establishing analogies between electromagnetic wave propagation [4] and gravitational phenomena [5]. Whereas uniformly moving STM systems are commonly associated with special-relativistic transformations, suitably engineered accelerated STM media can emulate non-inertial reference frames or, more generally, curved effective spacetime geometries characteristic of general relativity.

The capabilities of accelerated STM systems open several promising avenues for electromagnetic wave control, as illustrated in Fig. 1. Time-dependent Doppler shifting produces generalized frequency chirping (Fig. 1a) [3], inverse-designed interface trajectories enable arbitrary pulse shaping (Fig. 1b) [6], interactions of accelerated interfaces with dispersive media can form space-time focusing (Fig. 1c) [7] and distributed acceleration governed by appropriate general-relativistic metrics leads to gravity analogues (Fig. 1d) [4].

Despite this progress, the field remains at an early stage, with its development driven primarily by analytical and numerical investigations. Although experimental demonstrations of conventional time-varying and space-time-modulated media have established important foundations [8-10], the controlled experimental realization of genuinely accelerated modulation remains an outstanding challenge. Bridging this gap is essential to establish the practical capabilities of accelerated space-time engineering.

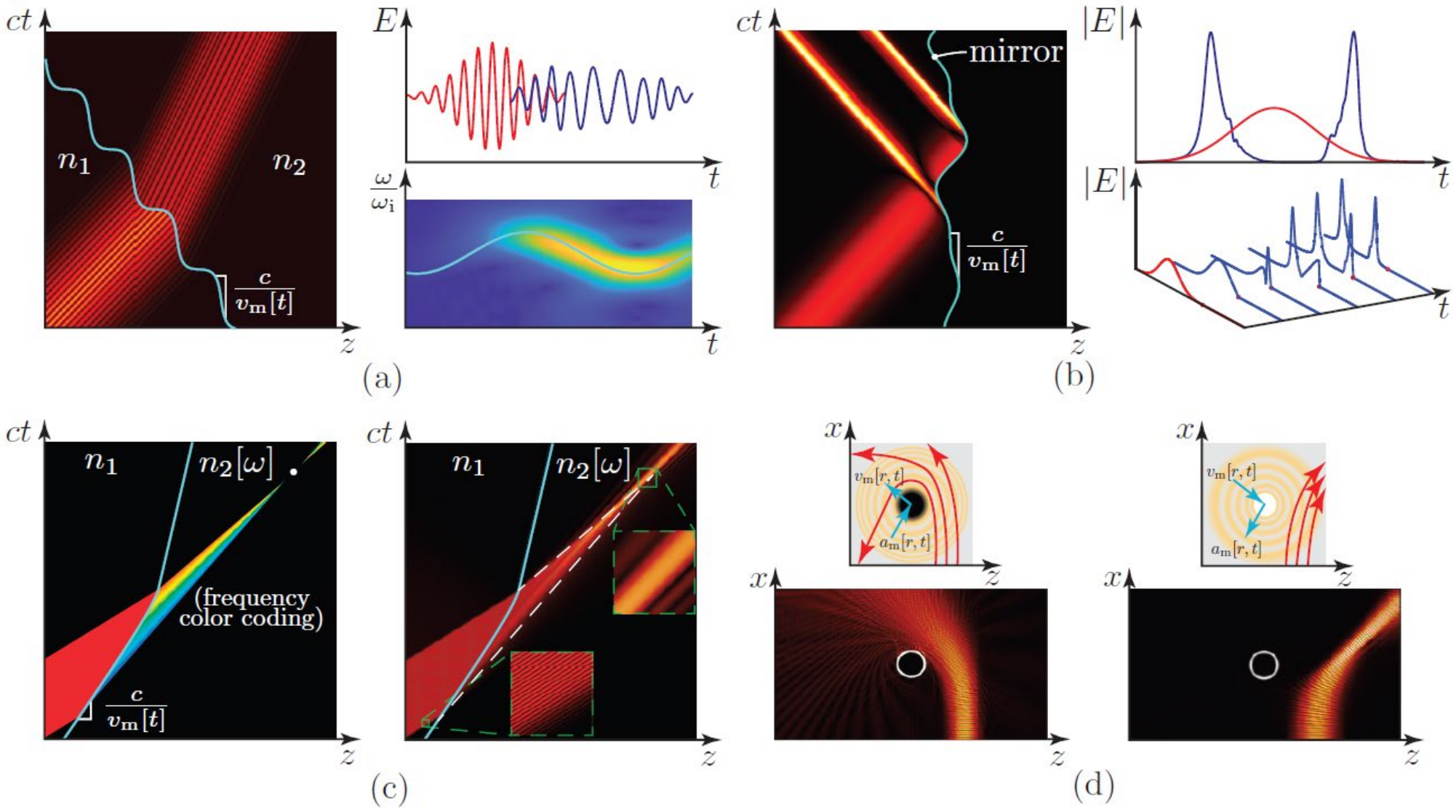

Fig. 1. Electromagnetic phenomena and application directions in accelerated space-time-modulation systems. (a) Generalized frequency chirping [3]. (b) Arbitrary pulse shaping [6]. (c) Space-time lensing [7]. (d) Gravity analogues [4].

## Challenges and opportunities

Although the fundamental electrodynamic principles of accelerated modulation have begun to emerge, advancing their distinctive capabilities into versatile and practical electromagnetic platforms requires progress in several interconnected areas. In particular, experimental realization, alongside theoretical and numerical modelling, accelerated periodic structures and quantum extensions present important opportunities for future research.

On one hand, experimental realization is arguably the most immediate challenge. Implementing a prescribed modulation trajectory requires precise control over the spatial and temporal evolution of the constitutive parameters. In particular, experiments must achieve appreciable modulation acceleration while maintaining sufficient modulation depth, bandwidth and spatial resolution. Material dispersion, losses and finite modulation response times will constrain the accessible trajectories and the achievable conversion efficiency, defining practical limits to trajectory engineering. On the other hand, theoretical and numerical modelling must evolve alongside the experimental development. Existing analytical descriptions predominantly address relatively simple geometries and specific classes of accelerated interfaces. Extending these frameworks to temporally dispersive media is particularly challenging because material dispersion is commonly formulated through frequency-dependent constitutive relations, whereas acceleration introduces explicitly time-dependent interface dynamics. Consequently, methods developed for uniformly moving interfaces cannot generally be transferred directly to nonuniform motion [11]. Moreover, further extensions are needed to account for graded, anisotropic and bianisotropic constitutive responses, as well as spatial dispersion. At the numerical level, full-wave solvers must accurately describe time-dependent boundaries, nonuniform velocities, repeated scattering events and the additional modes supported by dispersive materials.

A further opportunity lies in accelerated *periodic* structures. Space-time crystals and periodically structured media have been extensively investigated for stationary or uniformly travelling modulations [2], whereas their accelerated counterparts remain largely unexplored.

Although spatial periodicity may be preserved, a time-dependent modulation velocity generally breaks the space-time translational symmetry underlying conventional Bloch–Floquet descriptions of uniformly travelling structures. Understanding how band structures and harmonic coupling evolve during acceleration is essential for extending accelerated modulation to photonic and electromagnetic crystals, including both locally homogeneous and Bragg-scattering regimes.

Finally, extending accelerated modulation to quantum electromagnetic systems could provide control over quantum states in addition to classical waveforms. Nonuniform modulation or superluminal trajectories may enable the engineering of photon-pair creation and analogues of the dynamical Casimir effect with greater versatility. They could also facilitate programmable frequency conversion, spectral shaping and temporal compression of single-photon and multiphoton wave packets. Beyond controlling individual photons, accelerated modulation may also offer a means of engineering the spectral and temporal correlations of generated photon pairs, potentially enabling tailored entangled states. Realizing these possibilities will require a quantum theoretical framework describing trajectory-dependent Bogoliubov transformations associated with photon creation and the correlations between generated excitations.

Together, these challenges highlight the need for an integrated approach in which experimental platforms, analytical descriptions and numerical methods develop concurrently. Addressing them would establish accelerated modulation as a practical extension of space-time electromagnetic engineering while opening new directions in periodic structures and quantum-wave control.

## Future developments to address challenges

Progress towards practical accelerated space-time-modulation systems will depend on the development of experimental platforms that provide controllable modulation trajectories, supported by predictive theoretical and numerical tools. Figure 2 illustrates two complementary experimental routes: continuous- and discrete-modulation structures. A continuous-modulation implementation, illustrated in Fig. 2a for the optical regime, could exploit an ultrafast pump pulse to excite a nonlinear substrate and induce a space-time-dependent refractive-index perturbation. By engineering the spatiotemporal arrival of the pump pulse, for example using a spatial light modulator and suitable optical elements, the trajectory of the induced modulation can be tailored to produce nonuniform propagation velocities. Epsilon-near-zero materials, such as indium tin oxide (ITO), are particularly promising candidates because they can exhibit substantial refractive-index changes on ultrafast timescales [12]. An alternative implementation, shown in Fig. 2b for the microwave regime, could employ a transmission line loaded with electronically controlled switches. By programming the activation times of the individual switches using a field-programmable gate array (FPGA), a moving modulation front can be synthesized with a prescribed, time-dependent velocity. Unlike continuous optical modulation, this discrete approach offers direct electronic control over individual modulation elements, making it a flexible testbed for investigating accelerated scattering and waveform transformations. The two platforms offer complementary capabilities in terms of modulation speed, spatial resolution and experimental accessibility.

Experimental investigations should characterize both the imposed modulation trajectory and the incident and scattered electromagnetic fields. This would enable measured frequency shifts and waveform transformations to be compared directly with the prescribed trajectory, analytical predictions and full-wave simulations. Numerical models should incorporate finite device dimensions, realistic material dispersion, losses and non-ideal modulation responses to identify the limits of experimentally accessible transformations. In parallel, theoretical developments should extend existing scattering frameworks, including the recent space-time event scattering and extension method (STESEM) [13], to describe sequences of space-time scattering events in accelerated configurations. Extensions to temporally dispersive media and more general constitutive responses, together with systematic benchmarking against full-wave simulations, would help establish reliable design tools for accelerated interfaces.

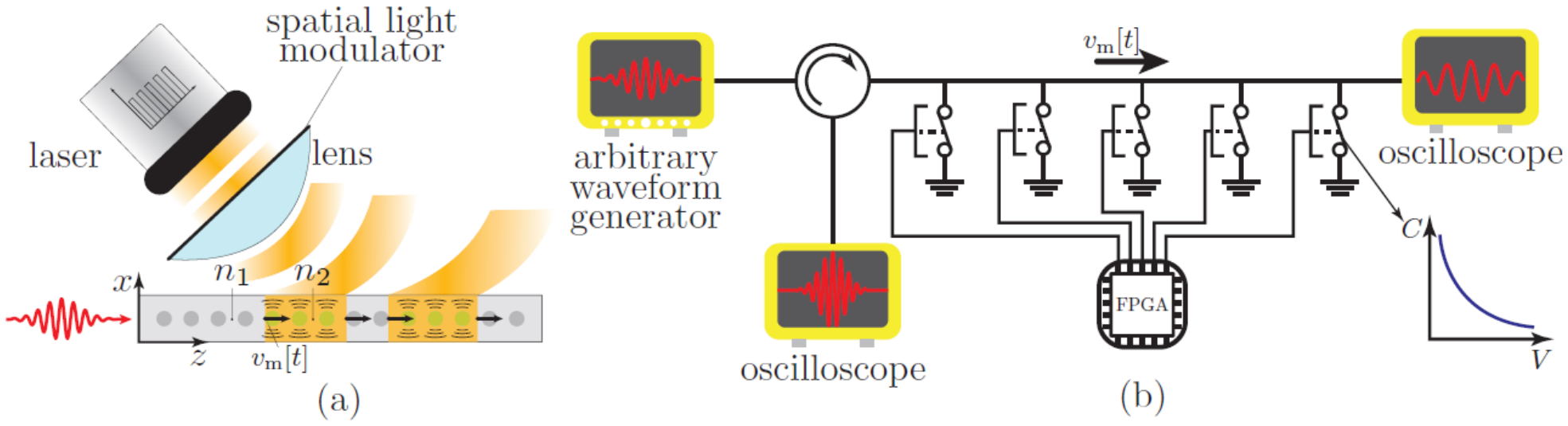

Fig. 2. Conceptual experimental realizations of accelerated space-time-modulation media. (a) Continuous-modulation (here optical) implementation. (b) Discrete-modulation (here microwave) implementation.

From an application perspective, research should initially target transformations for which acceleration offers a measurable advantage over conventional uniform-velocity modulation. Programmable frequency comb generation, frequency chirping, pulse compression and arbitrary waveform synthesis represent suitable benchmarks. Their performance should be assessed quantitatively in terms of bandwidth, efficiency, achievable waveform fidelity and temporal resolution, with direct comparisons against conventional signal-processing approaches. A central question is which transformations can be synthesized through prescribed trajectories under physical constraints such as causality, dispersion and finite modulation depth. Further investigations could explore cascaded interfaces and dispersion-assisted waveform engineering.

A separate research direction concerns the extension of accelerated modulation to multilayer systems and periodically modulated media. Transfer-matrix and coupled-mode formulations should be developed to describe Bragg scattering and harmonic coupling in the presence of nonuniform modulation velocities. Since global space-time periodicity may no longer hold, locally periodic approximations or generalized descriptions of evolving band structures could provide useful alternatives to conventional Bloch–Floquet analysis. These developments would open the way towards accelerated space-time crystals and more complex periodic electromagnetic structures, with potentially novel wave-propagation and band-engineering capabilities.

Finally, accelerated space-time modulation also offers opportunities for exploring quantum electromagnetic phenomena and synthetic space-time geometries. Quantum extensions could investigate how accelerated modulation affects quantum states of electromagnetic fields, potentially enabling photon-pair generation, photon correlations and other nonclassical wave phenomena.

## Concluding Remarks

Accelerated space-time modulation represents a transition from velocity engineering to trajectory engineering, enabling new forms of electromagnetic scattering and propagation. Its potential for generalized frequency chirping, arbitrary pulse shaping, space-time focusing and analogue-gravity phenomena motivates further development of experimental platforms, dispersion-aware modelling and accelerated periodic structures. Establishing the capabilities and fundamental limits of trajectory engineering could enable versatile electromagnetic waveform and propagation control, with further opportunities in quantum systems and synthetic spacetime geometries.

## Acknowledgments

K.D.K. is supported by the Research Foundation – Flanders (FWO) doctoral fellowship 1174526N.

## References

1. C. Caloz, Z.-L. Deck-Léger, A. Bahrami, O. C. Vicente and Z. Li, Generalized space-time engineered modulation (GSTEM) metamaterials: A global and extended perspective, IEEE Antennas Propag. Mag. 65, 60 (2022).
2. Z.-L. Deck-Léger, N. Chamanara, M. Skorobogatiy, M. G. Silveirinha and C. Caloz, Uniform-velocity space-time crystals, Adv. Photonics 1, 56002 (2019).
3. K. De Kinder, A. Bahrami and C. Caloz, Scattering and chirping at accelerated interfaces, Phys. Rev. Appl. 25, 014077 (2026).
4. A. Bahrami, Z.-L. Deck-Léger and C. Caloz, Electrodynamics of accelerated-modulation space-time metamaterials, Phys. Rev. Appl. 19, 054044 (2023).
5. K. Tanaka, Relativistic study of electromagnetic waves in the accelerated dielectric medium, J. Appl. Phys. 49, 4311 (1978).
6. A. Bahrami, K. De Kinder and C. Caloz, Arbitrary pulse shaping using accelerated interfaces, Small Struct., e202500340 (2025).
7. C. D’Exelle, K. De Kinder and C. Caloz, Space-time lensing by accelerated interfaces in dispersive media (2026), arXiv:2607.13780.
8. H. Moussa, G. Xu, S. Yin, E. Galiffi, Y. Ra’di and A. Alù, Observation of temporal reflection and broadband frequency translation at photonic time interfaces, Nat. Phys. 19, 863 (2023).
9. E. Lustig, O. Segal, S. Saha, E. Bordo, S. N. Chowdhury, Y. Sharabi, A. Fleischer, A. Boltasseva, O. Cohen, V. M. Shalaev and M. Segev, Time-refraction optics with single cycle modulation, Nanophotonics 12, 2221 (2023).
10. A. Ball, R. Secondo, D. Fomra, J. Wu, S. Saha, A. Agrawal, H. Lezec and N. Kinsey, A space-time knife-edge in epsilon-near-zero films for ultrafast pulse characterization, Laser Photonics Rev. 19, 2401462 (2025).
11. K. De Kinder and C. Caloz, Scattering at space-time interfaces between dispersive media (2026), arXiv:2604.00893.
12. S. Saha, O. Segal, C. Fruhling, E. Lustig, M. Segev, A. Boltasseva and V. M. Shalaev, Photonic time crystals: A materials perspective, Opt. Express 31, 8267 (2023).
13. K. De Kinder, A. Bahrami and C. Caloz. Space-time event scattering and extension method (STESEM): A universal framework for scattering in space-time metamaterials (2026), arXiv: 2608.03333.